\documentclass[a4paper,11pt]{article}
\IfFileExists{jheppub.sty}{\usepackage{jheppub}}{\usepackage{jhepstandin}}
\usepackage{amsmath,amssymb,graphicx,booktabs,placeins}
\usepackage[labelfont=bf,font=small]{caption}

\title{More Flavors, Earlier Hadron Melting: The Pion Mass at Finite Temperatures}

\author[a,b,c]{Narmin Nasibova}
\author[d]{and Xerxes D.\ Arsiwalla}

\affiliation[a]{Institute of Physics, Ministry of Science and Education,\\ H.\ Javid Avenue 131, AZ1073, Baku, Azerbaijan}
\affiliation[b]{Center for Theoretical Physics, Khazar University,\\ 41 Mehseti Str., AZ1096, Baku, Azerbaijan}
\affiliation[c]{Baku Engineering University,\\ Hasan Aliyev Str.\ 120, AZ0101, Khirdalan, Azerbaijan}
\affiliation[d]{Wolfram Institute for Computational Foundations of Science,\\ Champaign, IL, USA}

\emailAdd{n.nesibli88@gmail.com}
\emailAdd{x.d.arsiwalla@gmail.com}

\abstract{Understanding how light pseudoscalar mesons respond to a hot, strongly interacting medium is essential for mapping the low-energy phase structure of QCD. We compute the temperature dependence of the pion mass within the thermal soft-wall model of holographic QCD, in which the dilaton parameter $K^{2}(T)$ tracks the thermal quark condensate, combined with the in-medium Gell-Mann--Oakes--Renner relation. The analysis is carried out for several values of the pion decay constant $F$ and of the number of quark flavors $N_{f}$. We show that increasing $F$ raises the critical temperature $T_{c}$, at which the pion mass vanishes, while reducing the pion mass, whereas increasing $N_{f}$ lowers $T_{c}$. We derive closed-form expressions for $T_{c}$ and for the low-temperature behavior of $M_{\pi}(T)$ which make these trends explicit: $T_{c}$ grows linearly with $F$, with a slope fixed by $N_{f}$ and by the gravitational parameter $\alpha$. For $N_{f}=3$ and $F=87$~MeV we obtain $T_{c}\approx 179$~MeV, about 15\% above the lattice QCD crossover temperature, and we show that the consistency of the model restricts $\alpha$ from above. A direct bulk computation of the decay constant and of the pion mass confirms the in-medium GMOR relation and the value of $T_{c}$, while the holographic decay constant decreases more slowly than its one-loop counterpart, so that the pion mass decreases monotonically below $T_{c}$. Our results provide a transparent holographic baseline for how $F$ and $N_{f}$ govern the in-medium behavior of the pion near the chiral transition.}


\begin{document}
\maketitle
\flushbottom

\section{Introduction}

The study of hadron quantities such as masses, decay and coupling constants, and form factors at finite temperature is of great importance for understanding the properties of hot hadronic matter produced in collisions of heavy ions or protons~\cite{Nasibova:2025pion,Gutsche:2019mesons,Gutsche:2019baryons,Gutsche:2013,Mamedov:2021,Mamedov:2023,Nasibova:2022,Nasibova:2025omega}. The temperature dependence of hadron properties in this medium is a key source of information for understanding the low-energy behavior of quantum chromodynamics (QCD), the evolution of hadronic matter, and its phase transitions.

At low energies QCD is in the strong-coupling regime, where perturbation theory is not applicable. To overcome this difficulty, approaches based on holographic duality (the AdS/CFT correspondence) are widely used~\cite{Maldacena:1999,Natsuume:2015}. Holographic duality is a principle stating the equivalence between a strongly coupled quantum field theory and a gravity theory in a higher-dimensional space. According to this principle, all physical information about a quantum field theory living on the four-dimensional boundary is encoded in a gravity theory described in five-dimensional anti-de~Sitter (AdS) space (the bulk). The most important feature of the correspondence is its strong--weak duality: when the boundary theory is strongly coupled, the bulk gravity theory is weakly coupled and can be treated with conventional methods. Technically, the boundary values of bulk fields act as sources for the corresponding operators in the boundary theory, and the bulk action is identified with the generating functional of the boundary theory. Using this relation, one can compute correlation functions, hadron masses, form factors, charge densities, and coupling constants~\cite{Nasibova:2025pion,Gutsche:2019mesons,Gutsche:2019baryons,Gutsche:2013,Mamedov:2021,Mamedov:2023,Nasibova:2022,Nasibova:2025omega,  Nasibova:2026charge}.

After the discovery of the correspondence between five-dimensional gravity and four-dimensional quantum field theory, numerous models were constructed to address problems in particle physics and to study processes in hot media. One of the most effective among them is the soft-wall model of the AdS/QCD correspondence~\cite{Karch:2006,Erlich:2005,DaRold:2005}. In this model, a dilaton field is introduced into the bulk to break conformal symmetry and to ensure confinement. The model has been applied successfully to the calculation of phenomenological hadron characteristics, as well as to the description of the phase transition between hot hadronic matter and the quark--gluon plasma. In the holographic approach, a finite-temperature quantum field theory in the confined phase is dual to a gravity theory with the AdS--Schwarzschild metric. The deconfinement transition itself is interpreted as a first-order Hawking--Page transition between low-temperature thermal AdS and the high-temperature black hole~\cite{Herzog:2007}. Within this framework, the soft-wall model yields a more realistic meson spectrum than the hard-wall version. In particular, the deconfinement temperature obtained in the soft-wall model, approximately 191~MeV~\cite{Herzog:2007}, is close to the lattice QCD result ($\approx 192$~MeV)~\cite{Gutsche:2019mesons}. In various versions of the model, questions such as the dissociation of quarkonia, spectral functions of scalar glueballs and vector mesons, the dependence of the quark condensate on temperature and quark density, and the influence of the chemical potential have also been investigated. However, simple finite-temperature versions of the model took into account only the temperature-dependent ``warping'' of the metric. In more recent works, the assumption that the dilaton field itself depends on temperature has been put forward. This idea provides two sources of conformal symmetry breaking: the thermal deformation of the metric and the temperature-dependent dilaton~\cite{Gutsche:2019mesons,Gutsche:2019baryons}. In this work, based on this approach, the temperature dependence of hadron properties is investigated. To test the capabilities of the approach, the temperature dependence of the pion mass is calculated~\cite{Nasibova:2025pion}, and its variation with the pion decay constant $F$ and the number of quark flavors $N_{f}$ is studied. Such an analysis makes it possible to reveal the sensitivity to the model parameters and to clarify the relation between chiral symmetry breaking and the hadron spectrum.

The new elements of the present work are the following: (i)~we make explicit that, in the thermal soft-wall model, the dilaton parameter $K^{2}(T)$ follows the thermal quark condensate, so that the pion mass is obtained from the in-medium Gell-Mann--Oakes--Renner (GMOR) relation~\cite{Gasser:1987,Gerber:1989,GMOR:1968}; (ii)~we derive closed-form expressions for the critical temperature $T_{c}$ and for the low-temperature behavior of $M_{\pi}(T)$, which explain the numerical trends in $F$ and $N_{f}$; (iii)~we show that the consistency of the model bounds the gravitational parameter $\alpha$; (iv)~we compare the resulting $T_{c}$ with lattice QCD~\cite{HotQCD:2019,Brandt:2015}; and (v)~we test the input of the calculation by a direct bulk computation of the decay constant and of the pion mass.

The remainder of the paper is organized as follows. In Sec.~\ref{sec:model}, we review the soft-wall model at finite temperature. In Sec.~\ref{sec:mass}, we formulate the pion mass at finite temperature and derive its analytic properties. Section~\ref{sec:results} presents our numerical results and the comparison with lattice QCD, Sec.~\ref{sec:bulk} contains the bulk computation of $F(T)$ and $M_{\pi}(T)$, and Sec.~\ref{sec:concl} summarizes our conclusions.

\section{AdS/QCD Soft-Wall Model at Finite Temperature}
\label{sec:model}

The dynamics of the thermal soft-wall model of AdS/QCD is governed by a five-dimensional action, which specifies how the bulk fields propagate on the AdS background and how they couple to the temperature-dependent dilaton. This action serves as the starting point for the whole holographic construction: the equations of motion for the bulk fields, the profile functions, and ultimately the boundary observables are all derived from it, and it takes the following form~\cite{Nasibova:2025pion}:
\begin{equation}
S=\int d^{4}x\,dr\,\sqrt{-g}\,e^{-\varphi(r,T)}\,\mathcal{L}(x,r,T).
\label{eq:action}
\end{equation}
Here $g=\det g_{MN}$ is the determinant of the 5D metric $g_{MN}$ ($M,N=0,1,2,3,5$), $x=(t,\vec{x})$ are the Minkowski coordinates, $0\le r<\infty$ is the Regge--Wheeler tortoise coordinate, $\varphi(r,T)$ is the dilaton field and $\mathcal{L}$ is the Lagrangian of the bulk fields.

The metric of the AdS--Schwarzschild spacetime written in terms of the tortoise coordinate reads~\cite{Gutsche:2019mesons}:
\begin{equation}
ds^{2}=e^{2A(r)}f^{3/5}(r)\left[dt^{2}-\frac{(d\vec{x})^{2}}{f(r)}-dr^{2}\right],
\label{eq:metric}
\end{equation}
where $A(r)=\log(R/r)$ and $R$ is the AdS radius. At low temperatures $f(r)$ can be expanded in powers of $T$, $f(r)=1+O(T^{4}r^{4})$. The leading term reduces the AdS--Schwarzschild metric to the AdS--Poincar\'e metric, while the $O(T^{4})$ correction of the warping gives rise to the $T^{4}$ term in the mass spectrum, Eq.~(\ref{eq:spectrum}) \cite{Gutsche:2019mesons}. All other finite-temperature effects considered here are carried by the thermal dilaton field.

In this work, we employ the thermal generalization of the standard quadratic dilaton profile, in which the temperature dependence is introduced into the dilaton field through its coefficient. This choice preserves the simple analytic structure of the usual soft-wall model, so that the equations of motion remain exactly solvable, while allowing the thermal effects to be encoded in the dilaton~\cite{Gutsche:2019mesons}:
\begin{equation}
\varphi(r,T)=K^{2}(T)\,r^{2}.
\label{eq:dilaton}
\end{equation}
The parameter $K^{2}(T)$ in Eq.~(\ref{eq:dilaton}) is the parameter of spontaneous breaking of chiral symmetry; its explicit form was established in Refs.~\cite{Gutsche:2019mesons,Gutsche:2019baryons}:
\begin{equation}
K^{2}(T)=k^{2}\left[1+\rho(T)+O(T^{6})\right].
\label{eq:K2}
\end{equation}
The function $\rho(T)$ encodes the $T$ dependence of the dilaton field and was found to be of the form~\cite{Gutsche:2019baryons}:
\begin{eqnarray}
\rho(T)=\frac{9\alpha\pi^{2}}{16}\,\frac{T^{2}}{12F^{2}}-\frac{N_{f}^{2}-1}{N_{f}}\,\frac{T^{2}}{12F^{2}}
-\frac{N_{f}^{2}-1}{2N_{f}^{2}}\left(\frac{T^{2}}{12F^{2}}\right)^{2}+O(T^{6}).
\label{eq:rho}
\end{eqnarray}
Here $N_{f}$ is the number of quark flavors. The parameter $\alpha$ encodes the contribution of gravity to the restoration of chiral symmetry at the critical temperature $T_{c}$; unless stated otherwise we use $\alpha=0$, and the effect of $\alpha\neq0$ is studied in Sec.~\ref{sec:results}. The last two terms of Eq.~(\ref{eq:rho}) coincide with the low-temperature expansion of the quark condensate in chiral perturbation theory~\cite{Gasser:1987,Gerber:1989}. The pion decay constant $F$ is related to the parameter $k$ by $F=\sqrt{3}\,k/8$~\cite{Nasibova:2025pion,Gutsche:2019mesons,Gutsche:2019baryons}, i.e.\ $k=8F/\sqrt{3}$.

\section{Pion Mass at Finite Temperature}
\label{sec:mass}

At finite temperature and in the chiral limit, the meson mass spectrum was derived in Refs.~\cite{Nasibova:2025pion,Gutsche:2019mesons}:
\begin{align}
M_{nJ}^{2}(T)&=4K^{2}(T)\left[n+\frac{m+J}{2}\right]+\frac{4\pi^{4}T^{4}}{5K^{2}(T)}\,J(J+1)\nonumber\\
&\times\big[(m+1)(m+2)\nonumber\\
&\quad+(6n-J)(n+m+1)-nJ\big],
\label{eq:spectrum}
\end{align}
where $J$ denotes the meson spin, $n$ the radial quantum number and $m=N+L-2$, with $N$ the number of partons and $L$ the orbital angular momentum. For the pion we have $N=2$, $n=0$, $L=0$ and $J=0$. Since Eq.~(\ref{eq:spectrum}) is formulated in the chiral limit, where the quark masses vanish, it yields $M_{0}^{2}(T)=0$ for the pion, i.e., in the chiral limit the pion appears as a massless Goldstone mode for all $T<T_{c}$. A nonzero pion mass emerges only once chiral symmetry is broken explicitly by the quark masses, which gives the leading-order correction to the result above. To account for this effect, we use the temperature-dependent generalization of the GMOR relation~\cite{Nasibova:2025pion,Gasser:1987,GMOR:1968}:
\begin{equation}
M_{\pi}^{2}(T)=-\frac{(m_{u}+m_{d})\,\Sigma(T)}{F^{2}(T)}.
\label{eq:GMOR}
\end{equation}
Here $\Sigma(T)$ is the thermal quark condensate. In the thermal soft-wall model it follows the dilaton parameter, $\Sigma(T)/\Sigma(0)=K^{2}(T)/k^{2}=1+\rho(T)$~\cite{Gutsche:2019mesons,Gutsche:2019baryons}. At $T\neq0$ Lorentz invariance is broken and $F(T)$ in Eq.~(\ref{eq:GMOR}) is, strictly speaking, the temporal component of the pion decay constant; its difference from the spatial component appears only beyond one loop~\cite{Pisarski:1996,Toublan:1997}. The decay constant $F(T)$ was computed at one-loop order~\cite{Nasibova:2025pion,Gasser:1987}, with the result
\begin{equation}
F(T)=F\left[1-\frac{N_{f}}{2}\,\frac{T^{2}}{12F^{2}}+O(T^{4})\right].
\label{eq:FT}
\end{equation}
Both $\Sigma(T)$ and $F(T)$ therefore depend on the number of quark flavors $N_{f}$. Combining Eqs.~(\ref{eq:K2}), (\ref{eq:rho}), (\ref{eq:GMOR}) and (\ref{eq:FT}), we obtain the pion mass in the medium:
\begin{equation}
M_{\pi}(T)=M_{\pi}(0)\,\frac{\sqrt{1+\rho(T)}}{1-\dfrac{N_{f}T^{2}}{24F^{2}}},
\label{eq:Mpi}
\end{equation}
where $M_{\pi}(0)=\sqrt{-(m_{u}+m_{d})\,\Sigma(0)}/F$ is the vacuum pion mass.
In the numerical analysis the product $-(m_{u}+m_{d})\Sigma(0)=M_{\pi}^{2}(0)F^{2}=1.348\times10^{-4}$~GeV$^{4}$ is kept fixed, which corresponds, e.g., to $\Sigma(0)=-(250~\mathrm{MeV})^{3}$ and $m_{u}+m_{d}\approx 8.6$~MeV; hence $M_{\pi}(0)\propto1/F$.

Two analytic consequences of Eq.~(\ref{eq:Mpi}) are useful for interpreting the numerical results. At low temperature,
\begin{equation}
\frac{M_{\pi}(T)}{M_{\pi}(0)}=1+\left(\frac{1}{N_{f}}+\frac{9\alpha\pi^{2}}{16}\right)\frac{T^{2}}{24F^{2}}+O(T^{4}),
\label{eq:lowT}
\end{equation}
so the pion mass initially rises with temperature, and the rise is weaker for larger $N_{f}$; for $N_{f}=2$ and $\alpha=0$ the coefficient is $1/(48F^{2})$. The pion mass vanishes at the critical temperature $T_{c}$ at which the condensate vanishes, $1+\rho(T_{c})=0$. Solving this quadratic equation for $x_{c}=T_{c}^{2}/(12F^{2})$ gives
\begin{equation}
T_{c}=2\sqrt{3}\,F\sqrt{x_{c}},\qquad x_{c}=\frac{-a+\sqrt{a^{2}+4b}}{2b},
\label{eq:Tc}
\end{equation}
with
\begin{equation}
a=\frac{N_{f}^{2}-1}{N_{f}}-\frac{9\alpha\pi^{2}}{16},\qquad b=\frac{N_{f}^{2}-1}{2N_{f}^{2}}.
\nonumber
\end{equation}
Thus $T_{c}$ is strictly proportional to $F$, while the slope $T_{c}/F$ decreases with $N_{f}$: for $\alpha=0$ we find $T_{c}/F=2.643$, $2.061$, $1.761$ and $1.565$ for $N_{f}=2$, 3, 4 and 5, respectively. Finally, Eq.~(\ref{eq:Mpi}) is meaningful only if the condensate vanishes before $F(T)$ does, i.e.\ $x_{c}<2/N_{f}$. This requires $\alpha<\alpha_{\max}$, with $\alpha_{\max}=0.158$, $0.264$, $0.357$ and $0.449$ for $N_{f}=2$, 3, 4 and 5.

\paragraph{Why more flavors melt the pion earlier.}
The $N_{f}$ dependence of $T_{c}$ has a simple physical origin. With $N_{f}$ light flavors, spontaneous chiral symmetry breaking $SU(N_{f})_{L}\times SU(N_{f})_{R}\to SU(N_{f})_{V}$ produces $N_{f}^{2}-1$ Goldstone bosons: 3 pions for $N_{f}=2$, the 8 members of the pseudoscalar octet for $N_{f}=3$, and so on. At low temperature these Goldstone bosons are the lightest excitations and dominate the heat bath. Each thermally excited Goldstone boson, with $\langle\pi^{2}\rangle_{T}=T^{2}/12$, depletes the quark condensate, and since the condensate is normalized per flavor, each of them contributes with a weight $1/N_{f}$. The leading term of Eq.~(\ref{eq:rho}),
\begin{equation}
\frac{\Sigma(T)}{\Sigma(0)}=1-\underbrace{(N_{f}^{2}-1)}_{\text{number of Goldstones}}\times\frac{1}{N_{f}}\times\frac{T^{2}}{12F^{2}}+\dots,
\label{eq:Goldstone}
\end{equation}
is exactly this count. The coefficient $(N_{f}^{2}-1)/N_{f}$ takes the values 1.50, 2.67, 3.75 and 4.80 for $N_{f}=2$, 3, 4 and 5, i.e.\ it grows approximately linearly with $N_{f}$. A hot medium with more light flavors therefore contains more Goldstone modes per unit $T^{2}$, the condensate melts faster, and the zero of $1+\rho(T)$, at which the pion mass vanishes, is reached at a lower temperature: $T_{c}/F$ falls from 2.64 for $N_{f}=2$ to 1.57 for $N_{f}=5$. The same counting explains why the initial rise of $M_{\pi}(T)$ in Eq.~(\ref{eq:lowT}) is weaker for larger $N_{f}$: the depletion of $\Sigma(T)$, proportional to $(N_{f}^{2}-1)/N_{f}$, almost compensates the decrease of $F^{2}(T)$, proportional to $N_{f}$, leaving a net coefficient $1/N_{f}$. We note that this mechanism applies to light flavors only. For $N_{f}=4$ and 5 it assumes that the $c$ and $b$ quarks are light, which is not the case in nature, where heavy-quark mesons are Boltzmann suppressed in the heat bath; these cases therefore illustrate the trend rather than real QCD.

\section{Numerical Results}
\label{sec:results}

The thermal soft-wall model includes the parameter $k$, which is fixed by the pion decay constant through $k=8F/\sqrt{3}$~\cite{Gutsche:2019mesons}. We choose $F=0.087$, $0.093$, $0.1$, $0.13$ and $0.14$~GeV and examine the pion mass at finite temperature for $N_{f}=2$, 3, 4 and 5 with $\alpha=0$. The values $F\approx87$~MeV (chiral limit) and $F\approx92$~MeV (physical pion) are the phenomenologically relevant ones. The larger values, which correspond to the alternative normalization $f_{\pi}=\sqrt{2}F\approx130$~MeV, are included to expose the parametric dependence on $F$; note that they give $k\approx0.6$~GeV, which would overestimate the $\rho$-meson mass $M_{\rho}=2k$. Likewise, $N_{f}=4$ and 5 should be understood as a formal study of the flavor dependence, since the $c$ and $b$ quarks are far from the chiral limit.

\begin{figure}[!tbp]
\centering
\includegraphics[width=0.47\textwidth]{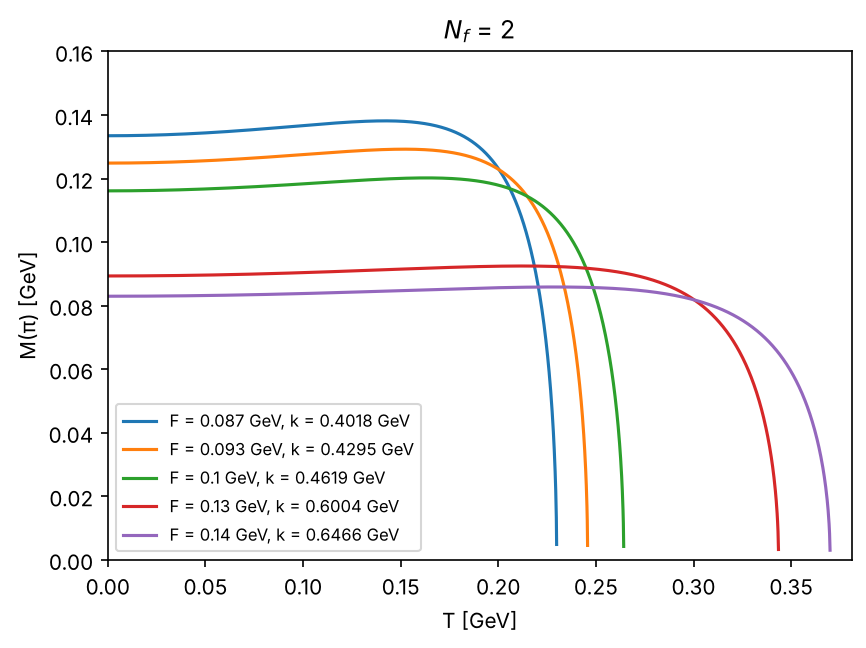}\hfill
\includegraphics[width=0.47\textwidth]{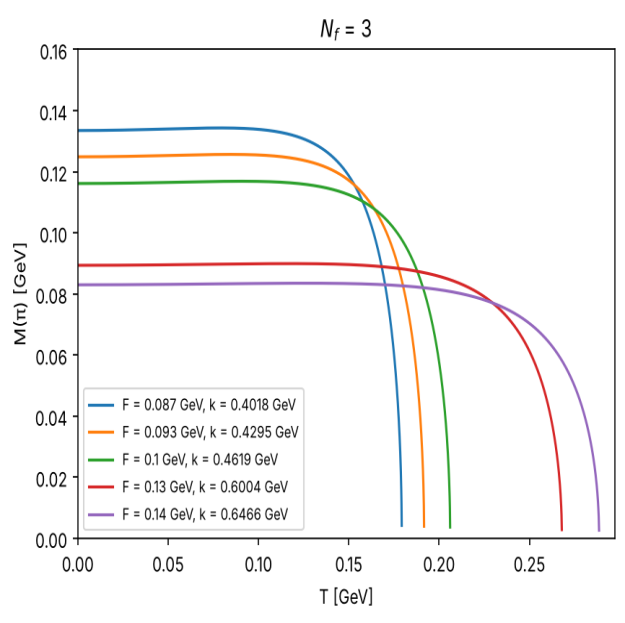}\\[4pt]
\includegraphics[width=0.47\textwidth]{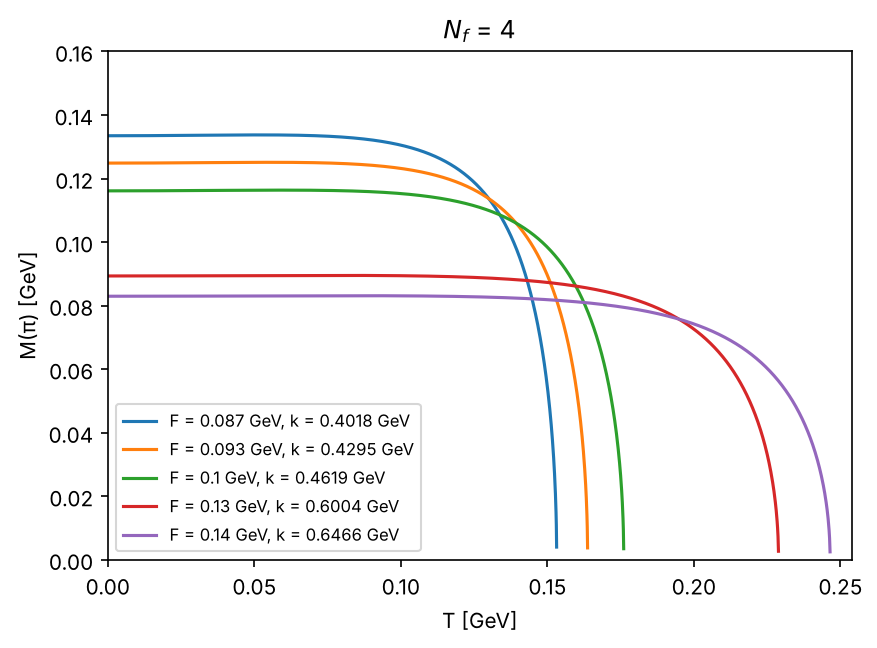}\hfill
\includegraphics[width=0.47\textwidth]{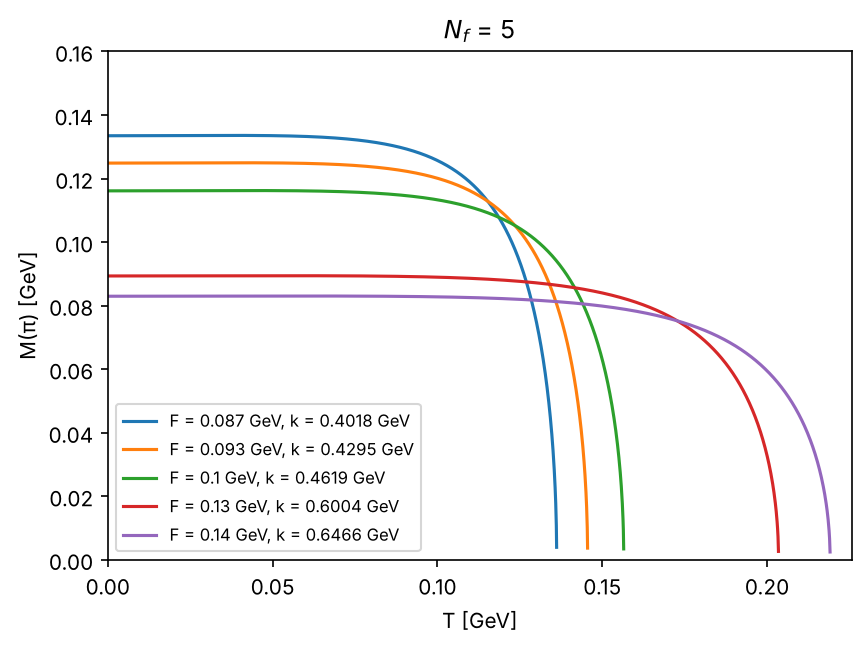}
\caption{Temperature dependence of the $\pi$ meson mass for different values of the pion decay constant $F$ and quark flavor numbers $N_{f}=2,3,4,5$ ($\alpha=0$).}
\label{fig:Mpi}
\end{figure}

The temperature dependence of the pion mass is shown in Fig.~\ref{fig:Mpi} for different values of $F$ and $N_{f}$. As $F$ increases, the pion mass at $T=0$ decreases [$M_{\pi}(0)\propto1/F$] and the critical temperature increases [$T_{c}\propto F$, Eq.~(\ref{eq:Tc})]. For $N_{f}=2$ the mass first rises slightly with temperature, in agreement with Eq.~(\ref{eq:lowT}), and then drops steeply to zero at $T_{c}$; for larger $N_{f}$ the initial rise is weaker and the drop occurs at lower temperature.

Table~\ref{tab:Mpi} lists the pion mass at $T=0$, 0.1 and 0.13~GeV for the different values of the pion decay constant, of the related model parameter $k$ and of $N_{f}$.

\begin{table}[!tbp]
\centering\small
\caption{Pion mass $M_{\pi}$ [GeV] at $T=0$, 0.1 and 0.13~GeV for different values of $F$, $k$ and $N_{f}$ ($\alpha=0$).}
\label{tab:Mpi}

\begin{tabular}{cccccc}
\toprule
$F$ [GeV] & $k$ [GeV] & $N_{f}$ & $T=0$ & $T=0.1$ GeV & $T=0.13$ GeV \\
\midrule
0.087 & 0.401836 & 2 & 0.13347 & 0.13666 & 0.13797 \\
 &  & 3 & 0.13347 & 0.13385 & 0.12939 \\
 &  & 4 & 0.13347 & 0.13051 & 0.11369 \\
 &  & 5 & 0.13347 & 0.12567 & 0.07497 \\
\midrule
0.093 & 0.429549 & 2 & 0.12486 & 0.12753 & 0.12880 \\
 &  & 3 & 0.12486 & 0.12546 & 0.12297 \\
 &  & 4 & 0.12486 & 0.12318 & 0.11368 \\
 &  & 5 & 0.12486 & 0.12008 & 0.09550 \\
\midrule
0.100 & 0.461880 & 2 & 0.11612 & 0.11831 & 0.11946 \\
 &  & 3 & 0.11612 & 0.11680 & 0.11551 \\
 &  & 4 & 0.11612 & 0.11526 & 0.10994 \\
 &  & 5 & 0.11612 & 0.11330 & 0.10050 \\
\midrule
0.130 & 0.600444 & 2 & 0.08932 & 0.09037 & 0.09101 \\
 &  & 3 & 0.08932 & 0.08983 & 0.08985 \\
 &  & 4 & 0.08932 & 0.08940 & 0.08866 \\
 &  & 5 & 0.08932 & 0.08894 & 0.08715 \\
\midrule
0.140 & 0.646632 & 2 & 0.08294 & 0.08378 & 0.08432 \\
 &  & 3 & 0.08294 & 0.08338 & 0.08346 \\
 &  & 4 & 0.08294 & 0.08307 & 0.08265 \\
 &  & 5 & 0.08294 & 0.08275 & 0.08167 
\end{tabular}

\end{table}

\begin{figure}[!tbp]
\centering
\includegraphics[width=0.62\textwidth]{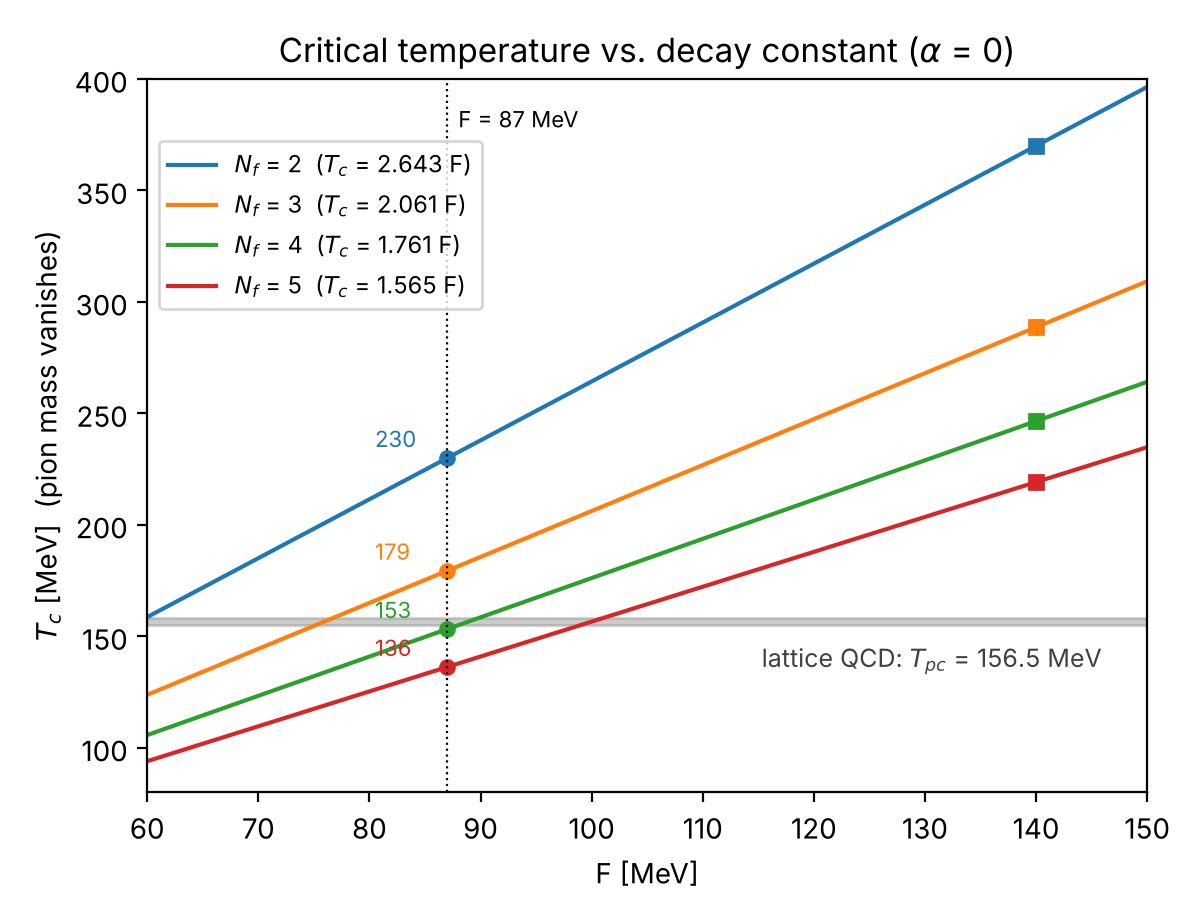}
\caption{Critical temperature $T_{c}$, at which the pion mass vanishes, as a function of the pion decay constant $F$ for $N_{f}=2,3,4,5$ ($\alpha=0$), from Eq.~(\ref{eq:Tc}). The lines are straight because $T_{c}\propto F$; the slope $T_{c}/F$ is given in the legend. Circles: $F=87$~MeV (values in MeV next to them); squares: $F=140$~MeV. These points coincide with the end points of the curves in Fig.~\ref{fig:Mpi}. The gray band is the lattice QCD crossover temperature $T_{pc}=156.5\pm1.5$~MeV~\cite{HotQCD:2019}.}
\label{fig:Tc}
\end{figure}

The critical temperatures obtained from Eq.~(\ref{eq:Tc}) are collected in Table~\ref{tab:Tc} and plotted versus $F$ in Fig.~\ref{fig:Tc}. Each line in Fig.~\ref{fig:Tc} gives, for a fixed number of flavors, the temperature at which the pion mass curve of Fig.~\ref{fig:Mpi} reaches zero, i.e.\ the end point of the curves in Fig.~\ref{fig:Mpi}. Since $T_{c}=(T_{c}/F)\,F$ with a constant slope, these lines are straight: this is the analytic origin of the observation that a larger $F$ shifts the melting point of the pion to higher temperatures. The slope decreases with $N_{f}$, so the lines for larger $N_{f}$ lie lower, which is the origin of the earlier melting for more flavors. The circles mark the physical value $F=87$~MeV, the squares the largest value $F=140$~MeV used in Fig.~\ref{fig:Mpi}, and the gray band the lattice QCD value. For the physically relevant case $N_{f}=3$ (light $u$, $d$, $s$ quarks) and $F=87$--93~MeV we obtain $T_{c}\approx179$--192~MeV, i.e.\ 15--20\% above the chiral crossover temperature $T_{pc}=156.5\pm1.5$~MeV of (2+1)-flavor lattice QCD~\cite{HotQCD:2019}. This overestimate is expected, since Eq.~(\ref{eq:rho}) is a truncated low-temperature expansion and $x_{c}\approx0.35$ is not small; a similar overshoot is known from chiral perturbation theory~\cite{Gasser:1987,Gerber:1989}. Reproducing the lattice value with Eq.~(\ref{eq:Tc}) would require $F\approx76$~MeV for $N_{f}=3$. The behavior $M_{\pi}\to0$ near $T_{c}$ should therefore be read as the signal of chiral symmetry restoration within the model rather than as a quantitative prediction for the pion pole mass; lattice studies of the pion quasiparticle below $T_{pc}$~\cite{Brandt:2015} provide the natural benchmark for Eq.~(\ref{eq:Mpi}) at $T\lesssim150$~MeV.

\begin{table}[!tbp]
\centering\small
\caption{Critical temperature $T_{c}$ [MeV] from Eq.~(\ref{eq:Tc}) for different values of $F$ and $N_{f}$ ($\alpha=0$).}
\label{tab:Tc}

\begin{tabular}{cccccc}
\toprule
$F$ [GeV] & $k$ [GeV] & $N_{f}=2$ & $N_{f}=3$ & $N_{f}=4$ & $N_{f}=5$ \\
\midrule
0.087 & 0.401836 & 229.9 & 179.3 & 153.2 & 136.2 \\
0.093 & 0.429549 & 245.8 & 191.7 & 163.7 & 145.6 \\
0.100 & 0.461880 & 264.3 & 206.1 & 176.1 & 156.5 \\
0.130 & 0.600444 & 343.6 & 268.0 & 228.9 & 203.5 \\
0.140 & 0.646632 & 370.0 & 288.6 & 246.5 & 219.1 \\
\bottomrule
\end{tabular}

\end{table}

\begin{figure}[!tbp]
\centering
\includegraphics[width=\textwidth]{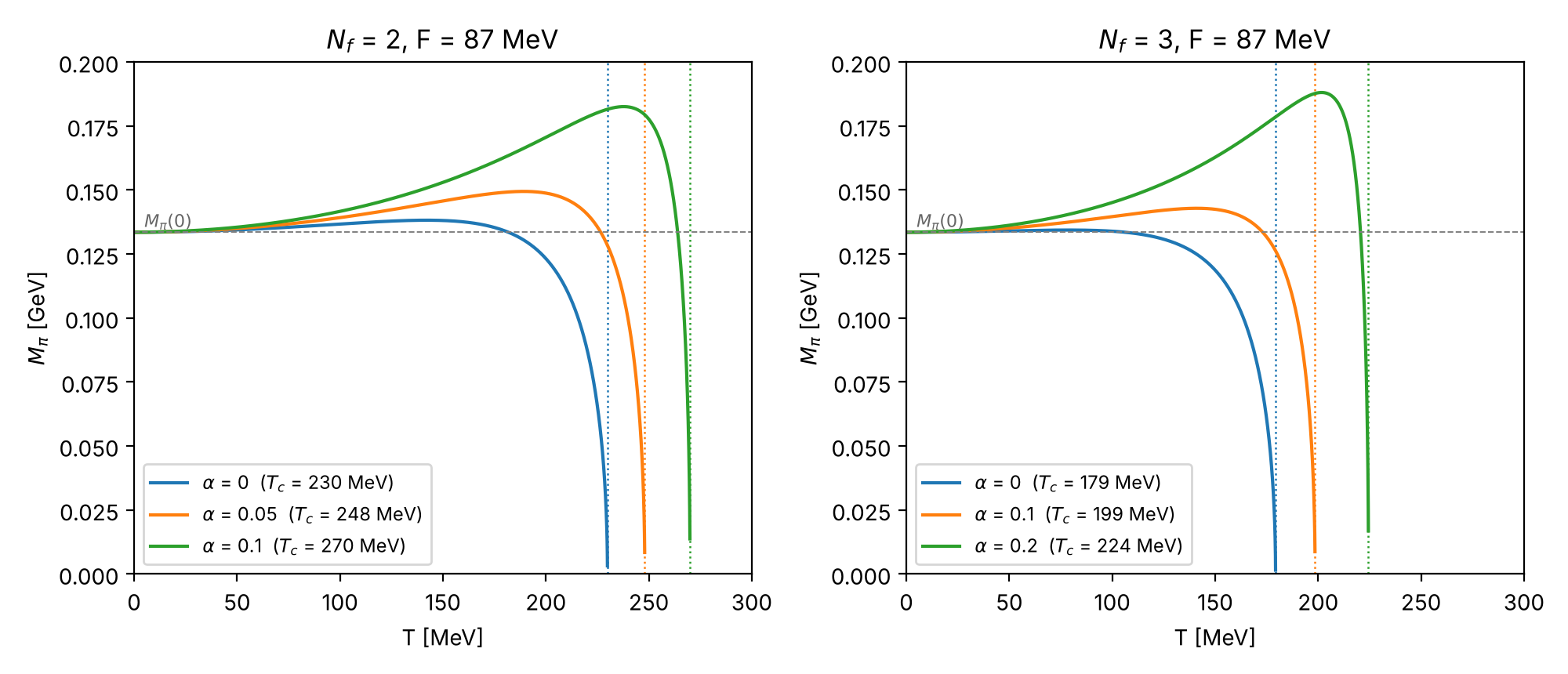}
\caption{Temperature dependence of the $\pi$ meson mass for different values of the gravitational parameter $\alpha$ at $F=87$~MeV: $N_{f}=2$ (left) and $N_{f}=3$ (right). The $\alpha=0$ curves are those of Fig.~\ref{fig:Mpi}. Dotted vertical lines mark $T_{c}$ for each $\alpha$ (values in the legend), the dashed horizontal line the vacuum mass $M_{\pi}(0)$. Increasing $\alpha$ raises both the pion mass at intermediate $T$ and $T_{c}$.}
\label{fig:alpha}
\end{figure}

All results above were obtained with $\alpha=0$. The influence of the gravitational parameter $\alpha$ is shown in Fig.~\ref{fig:alpha} for $F=0.087$~GeV, where the blue curves ($\alpha=0$) coincide with the $F=0.087$~GeV curves of Fig.~\ref{fig:Mpi}. A positive $\alpha$ weakens the decrease of the condensate in Eq.~(\ref{eq:rho}), so that the pion mass rises more strongly with temperature, Eq.~(\ref{eq:lowT}), and $T_{c}$ increases: for $N_{f}=2$ we obtain $T_{c}=230$, 248 and 270~MeV for $\alpha=0$, 0.05 and 0.1, and for $N_{f}=3$ we obtain $T_{c}=179$, 199 and 224~MeV for $\alpha=0$, 0.1 and 0.2. Since $\alpha>0$ moves $T_{c}$ further away from the lattice value and is bounded from above by $\alpha_{\max}$, the comparison with lattice QCD favors small values of $\alpha$. We note that for $\alpha$ close to $\alpha_{\max}$ the mass rises strongly before dropping to zero, because the denominator of Eq.~(\ref{eq:Mpi}) approaches zero near $T_{c}$; this is why we restrict Fig.~\ref{fig:alpha} to $\alpha\le0.1$ ($N_{f}=2$) and $\alpha\le0.2$ ($N_{f}=3$).

\section{Holographic Computation of the Decay Constant and the Pion Mass}
\label{sec:bulk}

In Secs.~\ref{sec:mass} and \ref{sec:results} the thermal condensate and the decay constant entered through Eqs.~(\ref{eq:K2}), (\ref{eq:rho}) and (\ref{eq:FT}). In this section we test this input by a direct computation in the bulk of the soft-wall model. This was done in \cite{Kelley:2011} at  zero temperature. Here, we shall extend that calculation for finite temperatures.  

Following Refs.~\cite{Erlich:2005,Karch:2006,Kwee:2008, Cao:2022pion}, chiral symmetry breaking is encoded in the vacuum profile of the bulk scalar field $X=v(z)/2$ dual to $\bar{q}q$,
\begin{equation}
v(z)=m_{q}\,\zeta\,z+\frac{\sigma}{\zeta}\,z^{3},\qquad \zeta=\frac{\sqrt{N_{c}}}{2\pi},
\label{eq:vz}
\end{equation}
where $m_{q}$ is the light quark mass, $\sigma$ the condensate parameter, and $z$ denotes the holographic coordinate ($z\equiv r$ in the low-temperature limit $f=1$ of Sec.~\ref{sec:model}), with the dilaton $\varphi=K^{2}(T)z^{2}$. Note that all the fields, including the VEV $v(z)$ have a temperature dependence. 
The axial-vector bulk-to-boundary propagator at zero momentum obeys
\begin{equation}
\partial_{z}\!\left(\frac{e^{-\varphi}}{z}\,\partial_{z}\mathcal{A}\right)-\frac{g_{5}^{2}v^{2}(z)\,e^{-\varphi}}{z^{3}}\,\mathcal{A}=0,\qquad \mathcal{A}(0)=1,
\label{eq:Aeom}
\end{equation}
with $g_{5}^{2}=12\pi^{2}/N_{c}$ and normalizability for $z\to\infty$, and the decay constant is given by~\cite{Erlich:2005}
\begin{equation}
F^{2}=-\frac{1}{g_{5}^{2}}\lim_{z\to0}\frac{\partial_{z}\mathcal{A}(z)}{z}.
\label{eq:Fhol}
\end{equation}
The pion is described by the longitudinal part $\phi$ of the axial-vector field and the phase $\pi$ of $X$, which obey the coupled equations~\cite{Erlich:2005,Kwee:2008}
\begin{align}
&\partial_{z}\!\left(\frac{e^{-\varphi}}{z}\,\partial_{z}\phi\right)+\frac{g_{5}^{2}v^{2}e^{-\varphi}}{z^{3}}\,(\pi-\phi)=0,\nonumber\\
&-M^{2}\,\partial_{z}\phi+\frac{g_{5}^{2}v^{2}}{z^{2}}\,\partial_{z}\pi=0,
\label{eq:pieom}
\end{align}
with $\phi(0)=\pi(0)=0$ and normalizability for $z\to\infty$. The lowest eigenvalue $M^{2}$ is the squared pion mass. We solve Eqs.~(\ref{eq:Aeom})--(\ref{eq:pieom}) numerically (shooting method).

At $T=0$ we take $k=0.4018$~GeV (i.e.\ $F=87$~MeV) and fix the two parameters of Eq.~(\ref{eq:vz}) by requiring $F=87$~MeV from Eq.~(\ref{eq:Fhol}) and $M_{\pi}(0)=133.5$~MeV, the vacuum values used in Sec.~\ref{sec:results}. This gives $m_{q}=4.76$~MeV and $\sigma=(242~\mathrm{MeV})^{3}$. The pion mass obtained as the bulk eigenvalue of Eq.~(\ref{eq:pieom}), $M_{\pi}=133.7$~MeV, agrees with the holographic GMOR relation $F^{2}M_{\pi}^{2}=2m_{q}\sigma$~\cite{Erlich:2005} to 0.2\%, confirming that the bulk model reproduces Eq.~(\ref{eq:GMOR}) at $T=0$. We stress that the nonzero pion mass here is entirely due to the explicit quark-mass term $m_{q}\zeta z$ in Eq.~(\ref{eq:vz}). In the chiral limit $m_{q}\to0$, which is the case described by Eq.~(\ref{eq:spectrum}), the lowest eigenvalue of Eq.~(\ref{eq:pieom}) vanishes and the pion is the massless Goldstone mode. Numerically, $M_{\pi}\propto\sqrt{m_{q}}$, as required by the GMOR relation: for $m_{q}=4.76$, $1.19$ and $0.048$~MeV we obtain $M_{\pi}=133.7$, $67.2$ and $13.5$~MeV, respectively, while $F$ changes by less than 1\%.

\begin{figure}[!tbp]
\centering
\includegraphics[width=\textwidth]{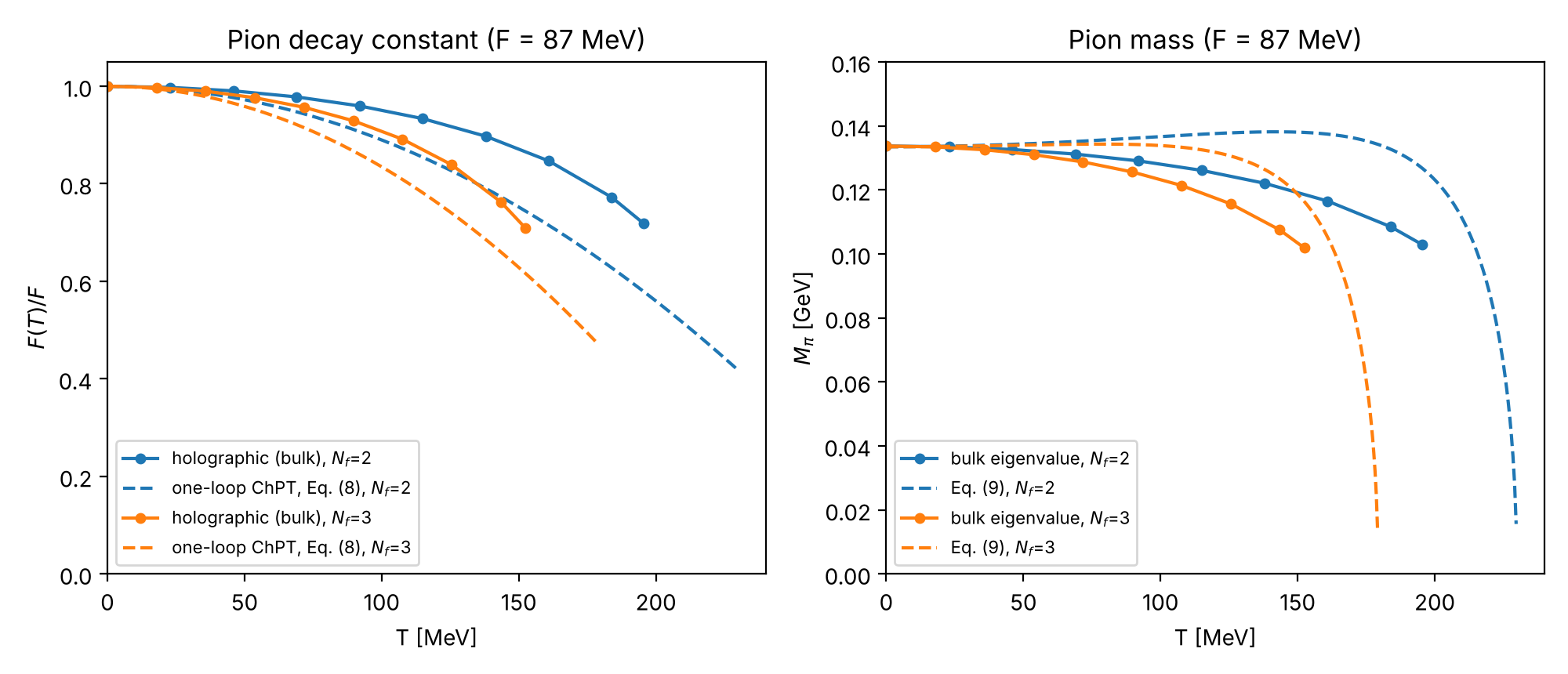}
\caption{Bulk (holographic) computation for $F=87$~MeV. Left: decay constant $F(T)/F$ from Eq.~(\ref{eq:Fhol}) (points) compared with the one-loop result, Eq.~(\ref{eq:FT}) (dashed). Right: pion mass from the bulk eigenvalue problem, Eq.~(\ref{eq:pieom}) (points), compared with Eq.~(\ref{eq:Mpi}) (dashed). Blue: $N_{f}=2$; orange: $N_{f}=3$. The bulk results are shown up to $T=0.85\,T_{c}$.}
\label{fig:bulk}
\end{figure}

At finite temperature we use the same thermal input as in Sec.~\ref{sec:mass}: the dilaton parameter $K(T)$ from Eq.~(\ref{eq:K2}) and the condensate $\sigma(T)=\sigma\,[1+\rho(T)]$, which corresponds to $\Sigma(T)/\Sigma(0)=1+\rho(T)$, with the quark mass $m_{q}$ fixed and $\alpha=0$. Solving Eqs.~(\ref{eq:Aeom})--(\ref{eq:pieom}) at each temperature, we obtain the holographic decay constant $F_{\rm hol}(T)$ and the bulk pion mass. The results are shown in Fig.~\ref{fig:bulk} and Table~\ref{tab:bulk} for $F=87$~MeV and $N_{f}=2,3$ up to $T=0.85\,T_{c}$; closer to $T_{c}$ the dilaton parameter $K(T)\to0$ and the numerical solution becomes unstable.

Three conclusions follow. (i) The holographic decay constant decreases with temperature more slowly than the one-loop result, Eq.~(\ref{eq:FT}); numerically, $F_{\rm hol}(T)/F\simeq[1+\rho(T)]^{1/4}$, to within 1\% for $T\lesssim0.6\,T_{c}$ and 3\% at $0.85\,T_{c}$. (ii) The bulk pion mass and the holographic GMOR value $\sqrt{2m_{q}\sigma(T)}/F_{\rm hol}(T)$ agree to better than 1\% at all temperatures, so the GMOR relation, Eq.~(\ref{eq:GMOR}), remains valid in the medium within the model. (iii) Because $F_{\rm hol}(T)$ falls more slowly than Eq.~(\ref{eq:FT}), the bulk pion mass decreases monotonically with temperature, approximately as $M_{\pi}(T)\simeq M_{\pi}(0)[1+\rho(T)]^{1/4}$ (within 4\% up to $0.85\,T_{c}$), and does not show the slight rise of Eq.~(\ref{eq:lowT}). The rise found in Sec.~\ref{sec:results} is therefore a consequence of the one-loop decay constant, while the vanishing of $M_{\pi}$ at $T_{c}$, the value of $T_{c}$ and its dependence on $F$ and $N_{f}$ are the same in both treatments, since all of them are fixed by the zero of $1+\rho(T)$.

\begin{table}[!tbp]
\centering\small
\caption{Holographic decay constant $F_{\rm hol}$, one-loop decay constant $F(T)$ of Eq.~(\ref{eq:FT}), bulk pion mass $M_{\pi}^{\rm bulk}$, holographic GMOR value $M_{\pi}^{\rm GMOR}=\sqrt{2m_{q}\sigma(T)}/F_{\rm hol}(T)$, and $M_{\pi}$ from Eq.~(\ref{eq:Mpi}), for $F=87$~MeV ($\alpha=0$). All quantities in MeV.}
\label{tab:bulk}

\begin{tabular}{ccccccc}
\toprule
$T/T_{c}$ & $T$ & $F_{\rm hol}$ & $F(T)$ & $M_{\pi}^{\rm bulk}$ & $M_{\pi}^{\rm GMOR}$ & Eq.~(\ref{eq:Mpi}) \\
\midrule
\multicolumn{7}{l}{$N_{f}=2$, $T_{c}=229.9$~MeV}\\
0.00 & 0.0 & 87.0 & 87.0 & 133.7 & 133.5 & 133.5 \\
0.20 & 46.0 & 86.2 & 85.0 & 132.6 & 132.4 & 134.2 \\
0.40 & 92.0 & 83.5 & 78.9 & 129.1 & 128.8 & 136.2 \\
0.60 & 137.9 & 78.1 & 68.8 & 122.1 & 121.7 & 138.1 \\
0.80 & 183.9 & 67.2 & 54.6 & 108.5 & 107.9 & 132.7 \\
0.85 & 195.4 & 62.6 & 50.4 & 102.9 & 102.2 & 126.8 \\
\midrule
\multicolumn{7}{l}{$N_{f}=3$, $T_{c}=179.3$~MeV}\\
0.00 & 0.0 & 87.0 & 87.0 & 133.7 & 133.5 & 133.5 \\
0.20 & 35.9 & 86.1 & 85.2 & 132.5 & 132.3 & 133.8 \\
0.40 & 71.7 & 83.2 & 79.6 & 128.7 & 128.4 & 134.3 \\
0.60 & 107.6 & 77.6 & 70.4 & 121.4 & 121.0 & 133.3 \\
0.80 & 143.5 & 66.4 & 57.4 & 107.5 & 106.8 & 123.5 \\
0.85 & 152.4 & 61.7 & 53.6 & 101.9 & 101.1 & 116.4 \\
\bottomrule
\end{tabular}

\end{table}

\FloatBarrier
\section{Conclusions and Discussion}
\label{sec:concl}

In this work, we computed the pion mass within the thermal soft-wall model of holographic QCD, combining the thermal dilaton parameter $K^{2}(T)$, which tracks the quark condensate, with the in-medium GMOR relation, for several values of the pion decay constant $F$ and the number of quark flavors $N_{f}$. Our main findings are summarized as follows.

First, the pion mass depends on temperature: it rises slightly at low $T$, as given analytically by Eq.~(\ref{eq:lowT}), and vanishes at the critical temperature $T_{c}$, where chiral symmetry is restored. Second, increasing $F$ lowers the vacuum pion mass [$M_{\pi}(0)\propto1/F$] and raises $T_{c}$ linearly, $T_{c}=2\sqrt{3}F\sqrt{x_{c}}$. Third, increasing $N_{f}$ lowers $T_{c}$, so that chiral restoration occurs earlier, because the number of Goldstone bosons in the heat bath, $N_{f}^{2}-1$, that deplete the condensate grows with $N_{f}$, Eq.~(\ref{eq:Goldstone}). Fourth, for $N_{f}=3$ and $F=87$~MeV the model gives $T_{c}\approx179$~MeV, about 15\% above the lattice crossover temperature, and the gravitational parameter is bounded, $\alpha<\alpha_{\max}(N_{f})$, with the lattice comparison favoring small $\alpha$. Fifth, a direct bulk computation confirms the in-medium GMOR relation to better than 1\%; the holographic decay constant follows approximately $F_{\rm hol}(T)/F\simeq[1+\rho(T)]^{1/4}$ and decreases more slowly than the one-loop result, so that in the full holographic treatment the pion mass decreases monotonically up to $T_{c}$. Our results for the pion mass here also hold for the recently introduced thermal AdS/QCD soft-wall model with modified propagators \cite{xerxesnarmin}, since the modification only affects the infra-red (IR)  region of the axial sector (large $z$ limit), leaving $F$ and the GMOR relation unchanged.

All in all, our results provide a transparent holographic baseline for how the fundamental QCD parameters $F$ and $N_{f}$ govern the in-medium behavior of the pion near the chiral transition. Possible extensions include a dynamical determination of the condensate $\sigma(T)$ from a bulk scalar potential, the inclusion of the thermal metric factor $f(r)$ in the bulk equations, the inclusion of a finite chemical potential, a direct comparison with lattice QCD data for the pion, and the study of other mesons within the same framework.

\acknowledgments
During the preparation of this work the authors used Claude (Anthropic) to assist with revising the language and presentation of the manuscript and to provide critical feedback on the text. The physical ideas, the model and the interpretation of the results are those of the authors, who have reviewed and verified all content and take full responsibility for the published article.


\begin{thebibliography}{99}

\bibitem{Maldacena:1999} J. Maldacena, ``The large-$N$ limit of superconformal field theories and supergravity,'' Int. J. Theor. Phys. \textbf{38}, 1113 (1999). \href{https://doi.org/10.1023/A:1026654312961}{doi:10.1023/A:1026654312961}

\bibitem{Natsuume:2015} M. Natsuume, \textit{AdS/CFT Duality User Guide}, Lect. Notes Phys. \textbf{903} (Springer, 2015). \href{https://doi.org/10.48550/arXiv.1409.3575}{arXiv:1409.3575}

\bibitem{Nasibova:2025pion} N. Nasibova and X. D. Arsiwalla, ``Pion phenomenology from the thermal soft-wall model of holographic QCD,'' Phys. Rev. D \textbf{112}, 116010 (2025). \href{https://doi.org/10.1103/m327-xs85}{doi:10.1103/m327-xs85}

\bibitem{Gutsche:2019mesons} T. Gutsche, V. E. Lyubovitskij, I. Schmidt, and A. Y. Trifonov, ``Mesons in a soft-wall AdS-Schwarzschild approach at low temperature,'' Phys. Rev. D \textbf{99}, 054030 (2019). \href{https://doi.org/10.1103/PhysRevD.99.054030}{doi:10.1103/PhysRevD.99.054030}

\bibitem{Gutsche:2019baryons} T. Gutsche, V. E. Lyubovitskij, I. Schmidt, and A. Y. Trifonov, ``Baryons in a soft-wall AdS-Schwarzschild approach at low temperature,'' Phys. Rev. D \textbf{99}, 114023 (2019). \href{https://doi.org/10.1103/PhysRevD.99.114023}{doi:10.1103/PhysRevD.99.114023}

\bibitem{Gutsche:2013} T. Gutsche, V. E. Lyubovitskij, I. Schmidt, and A. Vega, ``Chiral symmetry breaking and meson wave functions in soft-wall AdS/QCD,'' Phys. Rev. D \textbf{87}, 056001 (2013). \href{https://doi.org/10.1103/PhysRevD.87.056001}{doi:10.1103/PhysRevD.87.056001}

\bibitem{Mamedov:2021} Sh. Mamedov and N. Nasibova, ``Temperature dependence of $\rho$ meson-nucleon coupling constant from the AdS/QCD soft-wall model,'' Phys. Rev. D \textbf{104}, 036010 (2021). \href{https://doi.org/10.1103/PhysRevD.104.036010}{doi:10.1103/PhysRevD.104.036010}

\bibitem{Mamedov:2023} Sh. Mamedov and N. Nasibova, ``Axial-vector form factor of nucleons at finite temperature from the AdS/QCD soft-wall model,'' Int. J. Mod. Phys. A \textbf{38}, 2350131 (2023). \href{https://doi.org/10.1142/S0217751X23501312}{doi:10.1142/S0217751X23501312}

\bibitem{Nasibova:2022} N. Nasibova, ``Meson-$\Delta$ and meson-nucleon-$\Delta$ transition coupling constants in the soft-wall model of holographic QCD at finite temperature,'' Lett. High Energy Phys. \textbf{326}, 31526 (2022). \href{https://doi.org/10.48550/arXiv.2211.10179}{arXiv:2211.10179}

\bibitem{Nasibova:2025omega} N. Nasibova, ``Isospin symmetry of $\omega$ meson at finite temperature in the soft-wall model of holographic QCD,'' Few-Body Syst. \textbf{66} (2025). \href{https://doi.org/10.1007/s00601-024-01977-3}{doi:10.1007/s00601-024-01977-3}


\bibitem{xerxesnarmin} N. Nasibova, X. D. Arsiwalla, and Sh. Nagiyev, ``$N\to\Delta$ transition form factors in the thermal AdS/QCD soft-wall model with modified propagators,'' arXiv:2610.31395 [hep-ph] (2026). \href{https://doi.org/10.48550/arXiv.2610.31395}{arXiv:2610.31395}

\bibitem{Nasibova:2026charge} N. Nasibova and X. D. Arsiwalla, ``Pion charge density in the thermal soft-wall model of holographic QCD,'' J. Artif. Intell. Tech. Sci. \textbf{1}(S1), 24 (2026). \href{https://aitsjournal.com/index.php/pub/article/view/13}{aitsjournal.com/index.php/pub/article/view/13}

\bibitem{Karch:2006} A. Karch, E. Katz, D. T. Son, and M. A. Stephanov, ``Linear confinement and AdS/QCD,'' Phys. Rev. D \textbf{74}, 015005 (2006). \href{https://doi.org/10.1103/PhysRevD.74.015005}{doi:10.1103/PhysRevD.74.015005}

\bibitem{Erlich:2005} J. Erlich, E. Katz, D. T. Son, and M. A. Stephanov, ``QCD and a holographic model of hadrons,'' Phys. Rev. Lett. \textbf{95}, 261602 (2005). \href{https://doi.org/10.1103/PhysRevLett.95.261602}{doi:10.1103/PhysRevLett.95.261602}

\bibitem{DaRold:2005} L. Da Rold and A. Pomarol, ``Chiral symmetry breaking from five-dimensional spaces,'' Nucl. Phys. B \textbf{721}, 79 (2005). \href{https://doi.org/10.1016/j.nuclphysb.2005.05.009}{doi:10.1016/j.nuclphysb.2005.05.009}

\bibitem{Herzog:2007} C. P. Herzog, ``A holographic prediction of the deconfinement temperature,'' Phys. Rev. Lett. \textbf{98}, 091601 (2007). \href{https://doi.org/10.1103/PhysRevLett.98.091601}{doi:10.1103/PhysRevLett.98.091601}

\bibitem{Gasser:1987} J. Gasser and H. Leutwyler, ``Light quarks at low temperatures,'' Phys. Lett. B \textbf{184}, 83 (1987). \href{https://doi.org/10.1016/0370-2693(87)90492-8}{doi:10.1016/0370-2693(87)90492-8}

\bibitem{Gerber:1989} P. Gerber and H. Leutwyler, ``Hadrons below the chiral phase transition,'' Nucl. Phys. B \textbf{321}, 387 (1989). \href{https://doi.org/10.1016/0550-3213(89)90349-0}{doi:10.1016/0550-3213(89)90349-0}

\bibitem{GMOR:1968} M. Gell-Mann, R. J. Oakes, and B. Renner, ``Behavior of current divergences under SU(3)$\times$SU(3),'' Phys. Rev. \textbf{175}, 2195 (1968). \href{https://doi.org/10.1103/PhysRev.175.2195}{doi:10.1103/PhysRev.175.2195}

\bibitem{Pisarski:1996} R. D. Pisarski and M. Tytgat, ``Propagation of cool pions,'' Phys. Rev. D \textbf{54}, R2989 (1996). \href{https://doi.org/10.1103/PhysRevD.54.R2989}{doi:10.1103/PhysRevD.54.R2989}

\bibitem{Toublan:1997} D. Toublan, ``Pion dynamics at finite temperature,'' Phys. Rev. D \textbf{56}, 5629 (1997). \href{https://doi.org/10.1103/PhysRevD.56.5629}{doi:10.1103/PhysRevD.56.5629}

\bibitem{HotQCD:2019} A. Bazavov \textit{et al.} (HotQCD Collaboration), ``Chiral crossover in QCD at zero and non-zero chemical potentials,'' Phys. Lett. B \textbf{795}, 15 (2019). \href{https://doi.org/10.1016/j.physletb.2019.05.013}{doi:10.1016/j.physletb.2019.05.013}

\bibitem{Brandt:2015} B. B. Brandt, A. Francis, H. B. Meyer, and D. Robaina, ``Pion quasiparticle in the low-temperature phase of QCD,'' Phys. Rev. D \textbf{92}, 094510 (2015). \href{https://doi.org/10.1103/PhysRevD.92.094510}{doi:10.1103/PhysRevD.92.094510}

\bibitem{Kwee:2008} H. J. Kwee and R. F. Lebed, ``Pion form factors in holographic QCD,'' JHEP \textbf{01}, 027 (2008). \href{https://doi.org/10.1088/1126-6708/2008/01/027}{doi:10.1088/1126-6708/2008/01/027}


\bibitem{Cao:2022pion} X. Cao, M. Baggioli, H. Liu, and D. Li, ``Pion dynamics in a soft-wall AdS-QCD model,'' JHEP \textbf{12}, 113 (2022). \href{https://doi.org/10.1007/JHEP12(2022)113}{doi:10.1007/JHEP12(2022)113}

\bibitem{Kelley:2011} T. M. Kelley, S. P. Bartz, and J. I. Kapusta, ``Pseudoscalar mass spectrum in a soft-wall model of AdS/QCD,'' Phys. Rev. D \textbf{83}, 016002 (2011). \href{https://doi.org/10.1103/PhysRevD.83.016002}{doi:10.1103/PhysRevD.83.016002}
\end{thebibliography}
\end{document}